\documentclass[preprint,12pt,authoryear]{elsarticle}

\usepackage{amssymb}
\usepackage{graphicx}
\usepackage{amsmath}
\usepackage{xurl}
\usepackage[hidelinks,breaklinks=true,hypertexnames=false]{hyperref}
\usepackage{booktabs}
\usepackage{array}
\usepackage{tabularx}
\usepackage{float}
\usepackage[final]{microtype}

\myfooter[L]{Europa Structura - Defense \& Security Research Series}

\begin{document}

\begin{frontmatter}

%% Title, authors and addresses

%% use the tnoteref command within \title for footnotes;
%% use the tnotetext command for theassociated footnote;
%% use the fnref command within \author or \affiliation for footnotes;
%% use the fntext command for theassociated footnote;
%% use the corref command within \author for corresponding author footnotes;
%% use the cortext command for theassociated footnote;
%% use the ead command for the email address,
%% and the form \ead[url] for the home page:
%% \title{Title\tnoteref{label1}}
%% \tnotetext[label1]{}
%% \author{Name\corref{cor1}\fnref{label2}}
%% \ead{email address}
%% \ead[url]{home page}
%% \fntext[label2]{}
%% \cortext[cor1]{}
%% \affiliation{organization={},
%%            addressline={},
%%            city={},
%%            postcode={},
%%            state={},
%%            country={}}
%% \fntext[label3]{}
\title{Fragmentation, Cooperation, and European Defence Readiness\\[0.5em]
\large Proposal for an analytical framework for procurement, industrial capacity, and security trade-offs}
\author{Europa Structura AISBL}
\address{Defence \& Security Research Series}

\author[inst1]{Mattias Bergstrom}
%\author[inst1,inst2]{Author Three}

\affiliation[inst1]{organization={Europa Structura AISBL},%Department and Organization
            %addressline={Address Two},
            city={Brussels},
            %postcode={22222},
            %state={State Two},
            country={Belgium}}
\affiliation[inst2]{organization={Technology Institute},%Department and Organization
            %addressline={Address Two},
            city={Frankfurt},
            %postcode={22222},
            %state={State Two},
            country={Germany}}

\author[inst1,inst2]{Bjoern Holste}

\begin{abstract}
European governments increasingly treat defence-industrial capacity as a security requirement, yet higher expenditure and more joint procurement do not automatically produce deployable capability. This paper examines how fragmentation across procurement demand, technical standards, production, supply chains and financing may affect European defence readiness, and how coordination can create countervailing dependencies or industrial concentration. It develops a framework linking these mechanisms to delivery, interoperability, resilience and life-cycle resource costs, and outlines a programme-level comparative research design using public procurement and industrial data. A descriptive EU-27 baseline illustrates the scale of current spending, while differences in definitions and denominators caution against treating spending targets as measures of capability or savings. The paper does not estimate a causal fragmentation premium; it identifies the data and counterfactuals needed to test one. It argues that joint procurement should be assessed not as an end in itself, but by whether it improves timely capability and sustainable industrial capacity without undermining resilience, competition or sovereign options.
\end{abstract}

%%Graphical abstract
%\begin{graphicalabstract}
%\includegraphics{grabs}
%\end{graphicalabstract}

%%Research highlights
%\begin{highlights}
%\item Finance innovations come in waves, we're now entering the third
%\item Technological advances in AI make services imaginable that were economically prohibitive before
%\item Consumers will benefit in multiple dimensions from the coming revolution
%\end{highlights}

\begin{keyword}
%% keywords here, in the form: keyword \sep keyword
European security \sep European defence policy \sep Defence industrial base \sep Joint procurement \sep Defence readiness \sep Supply-chain resilience
\end{keyword}

\end{frontmatter}

%% \linenumbers

%% main text

\section{Policy and Empirical Context}
The European Defence Agency (EDA) reports a substantial increase in EU-27 defence expenditure and procurement. Table~\ref{tab:spending-baseline} separates reported 2025 estimates from 2026 projections and from arithmetic derived here. These are spending measures; they do not, on their own, demonstrate the efficiency, readiness or economic value of acquired capabilities \citep{noauthor_defence_nodate}.

\begin{table}[htbp]
\centering
\small
\caption{EU-27 defence spending context. Source: EDA Defence Data \citep{noauthor_defence_nodate}; derived calculation shown in table.}
\label{tab:spending-baseline}
\begin{tabularx}{\linewidth}{@{}>{\raggedright\arraybackslash}p{0.29\linewidth}>{\raggedright\arraybackslash}p{0.31\linewidth}>{\raggedright\arraybackslash}X@{}}
\toprule
Measure & Value and status & Basis \\
\midrule
Defence expenditure, 2025 & €418 billion; reported estimate & EDA-reported \\
Defence expenditure, 2026 & €454 billion; projection & EDA projection \\
Equipment procurement, 2025 & €115 billion; reported & EDA-reported \\
Collaborative equipment procurement, 2025 & 24\%; reported share & EDA-reported \\
Collaborative procurement, 2025 & Approximately €27.6 billion; derived & €115 billion $\times$ 24\%; rounded EDA inputs \\
Defence R\&D, 2025 / 2026 & €17 billion reported / €20 billion projected & EDA-reported / projected \\
\bottomrule
\end{tabularx}
\end{table}

In its 2025 White Paper, the European Commission and High Representative describe fragmented national markets, constrained scale and critical dependencies, and call for more demand aggregation, interoperability and faster industrial production \citep{european_commission_white_paper_2025}. The EDA maintains a voluntary collective benchmark of 35\% collaborative equipment procurement \citep{noauthor_defence_2026}; the Commission's October 2025 Readiness Roadmap 2030 specifies an end-2027 milestone of at least 40\% joint defence procurement \citep{european_commission_readiness_roadmap_2025}. Their denominators and programme coverage differ and must be reconciled before either measure is treated as a common statistical target.

The central research question is how much capability and industrial capacity Europe acquires for a given level of expenditure under alternative procurement and production arrangements. The operational question is how institutions can monitor these relationships consistently and distinguish verified trends from untested interpretations.
\section{Conceptual Framework}
Fragmentation is defined as institutional or market separation that creates avoidable incremental resource use, delay, duplicated fixed cost or reduced investment scale relative to a credible coordination counterfactual. Not every form of diversity is inefficient. Multiple suppliers, sovereign design capacity, redundancy and geographically dispersed production may improve competition and resilience.
We distinguish six mechanisms:
\begin{enumerate}
\item Demand fragmentation: inconsistent specifications and procurement timing limit economies of scale.
\item Certification and standards divergence: repeated tests or incompatible interfaces increase integration costs.
\item Production fragmentation: dispersed low-volume runs can increase fixed cost per unit and reduce learning effects.
\item Supply dependencies: concentration and restricted substitutability increase disruption exposure.
\item Financing fragmentation: inconsistent order visibility and insufficient long-duration contracting can raise supplier capital costs.
\item Knowledge fragmentation: duplicated R\&D and poorly shared data reduce technology diffusion.
\end{enumerate}

Each mechanism requires its own measurable indicators. Adding them without accounting for overlap would double-count costs.

\subsection{Research Questions and Testable Hypotheses}
Based on the above, we formulate the following research questions and hypothesis:
\begin{enumerate}
\item[\textit{}{RQ1}] Conditional on platform complexity, contract duration and inflation, are comparable joint procurement programmes associated with lower unit costs than separate national programmes?
\item[\textit{RQ2}] Does a larger aggregated order book correlate with reduced lead times or greater investment in production capacity?
\item[\textit{RQ3}] Which technical, contractual or regulatory differences produce measurable duplicate costs?
\item[\textit{RQ4}] Do coordinated purchasing patterns improve competition and supplier diversity, or can they increase industrial concentration?
\item[\textit{RQ5}] Can predictable multiyear procurement materially affect the cost and availability of growth capital for smaller suppliers?
\end{enumerate}

Subsequently, the Hypotheses are directional and unproven: 
\begin{enumerate}
    \item[\textit{H1}] demand aggregation may lower procurement unit costs where specifications are comparable
    \item[\textit{H2}] stable order flow may accelerate investment
    \item[\textit{H3}] harmonised interfaces may reduce duplicated testing
    \item[\textit{H4}] the same reforms can create concentration or sovereign-dependence costs that offset some savings

\end{enumerate}

\section{Proposed Data Design and Estimation Strategy}
We suggest to base the implementation of the study on openly available public data to support for replicability. As primary unit of observation we suggest to select the procurement programme by product family, customer country, supplier configuration, contract year and delivery cohort. A secondary unit maps firm-level industrial capacity by sector, country and year.

Candidate public sources include EDA Defence Data \citep{noauthor_defence_2026}; procurement notices published through Tenders Electronic Daily (TED) \citep{ted_advanced_search}; Commission industrial strategy documents \citep{european_commission_white_paper_2025,noauthor_first-ever_2026}; listed-company annual financial reports in European Single Electronic Format (ESEF) \citep{esma_electronic_reporting}; national budget documents published by the relevant ministries and legislatures; Eurostat's detailed database, including industrial statistics and COMEXT international trade data \citep{eurostat_database}; and patent records searchable through the European Patent Office's Espacenet service \citep{epo_espacenet}. Supplier disclosures may supplement these sources where access and reuse are permitted. TED notices and listed-company reporting do not constitute complete coverage of defence procurement or the supplier base; procurement records may omit quantities, modifications or classified contract terms. Each dataset must therefore be scored for completeness, comparability and publication restrictions.

The core variables will be initial and revised contract price; quantity and delivery schedule; technical class; contractual scope; customer group; production run; supplier concentration; contract duration; reported R\&D; certification events; publicly disclosed financing and capital expenditure. Monetary series should be adjusted for price level, exchange rates and purchasing-power comparability where justified.

A versioned codebook, source register and frozen input snapshots should accompany published numeric findings\footnote{We prefer the usage of EU based provider \href{https://codeberg.com}{codeberg} for version control and data sharing.}. For continuous intelligence, each monitored item must retain its source, observation date, retrieval date, definition, revision history and evidence status. Source-specific legal, licensing and confidentiality constraints must be recorded.

\subsection{Estimation Strategy}
The preferred approach is matched programme analysis or event-study designs around observable procurement coordination changes. Matching variables must include product type, requirements, scale, complexity, contract timing and delivery terms. Differences between programme types must not automatically be interpreted as causal; the proposed identification tests and decision rules are specified in ~\ref{app:replication}.

For programme $i$, define an observed life-cycle resource cost $C_{\mathrm{obs}}(i)$ and an estimated coordinated counterfactual $C_{\mathrm{cf}}(i)$. The fragmentation increment is $\Delta(i) = C_{\mathrm{obs}}(i) - C_{\mathrm{cf}}(i)$, after netting resilience, transition and coordination costs. Aggregated incremental cost is the sum of non-overlapping programme increments within an explicitly defined coverage population.

The analysis shall account separately for procurement price, delay cost, duplicated R\&D, certification cost, financing effects and resilience trade-offs. Aggregate components shall only be used if causal mechanisms are distinct and double counting can be excluded.

\subsection{Industrial Capacity and Financing}
A second empirical component would examine investment constraints: supplier capital intensity, multiyear order visibility, financing costs, the time between purchase commitment and production delivery, and barriers to cross-border investment. A robust analysis would distinguish constraints caused by procurement structure from constraints caused by labour, energy, export rules, skills or proprietary technology.

\href{https://europa-structura.eu}{Europa Structura’s} broader research on European capital-market fragmentation motivates this question but does not establish that the same estimated economic losses apply to defence. Any defence-finance finding must be independently evidenced.

\subsection{Policy Options and Trade-offs}
Potential interventions for evaluation include coordinated requirement specifications, shared procurement calendars, interoperable technical standards, transparent supplier-capacity monitoring, multiyear contracting and targeted financing for capacity expansion.

Assessment should include competition, security of supply, resilience, sovereign control, export-law feasibility, implementation burden, contractual lock-in and total life-cycle cost. There is no assumption that centralisation is always optimal.

\subsection{Limitations and Research Integrity}
Defence expenditure categories vary in coverage; contract-level comparability is difficult; classified data may hide key factors; selection bias affects voluntary collaboration; delivery times depend on changing requirements; and geopolitical shocks can confound cost comparisons. Public evidence is likely to support partial rather than comprehensive estimates. The research should report uncertainty intervals, coverage and omitted mechanisms prominently.

\section{Preliminary Conclusion and Institutional Purpose}
The reported spending figures establish the scale of the policy challenge, not a quantified fragmentation premium. Whether differences in procurement and production arrangements generate net avoidable costs remains an empirical question. This proposal therefore sets out a staged monitoring and evaluation agenda rather than a completed causal estimate. Any future intelligence capability should begin with verified baselines, documented changes and explicit limitations; original euro-denominated loss estimates must await credible programme-level evidence.

\section{Continuous European Defence Industrial Intelligence Programme}
The proposed programme will transform this research design into a sustained, independent monitoring and decision-support capability. Its primary coverage is the EU-27 defence industrial base, cross-border procurement and financing, with relevant non-EU dependencies included where supported by sources. Intended users include national defence and finance ministries, procurement authorities, EU institutions, defence companies, development banks and institutional investors. The programme will examine economic and industrial implications, not provide operational military intelligence.

The recurring question for every reporting cycle is: what changed, how reliable is the evidence, why does it matter for European procurement efficiency and industrial resilience, and what should institutions investigate or decide next? National comparisons must account for different responsibilities, procurement definitions and security requirements.

\subsection{Intelligence Products and Reporting Cadence}
\textit{Weekly Defence Intelligence Brief} (proposed 3 to 5 pages): source-linked changes in major procurement decisions, collaborative programmes, contract awards and revisions, production investments, bottlenecks, supply dependencies and relevant regulatory developments. Each material item will identify the event date, countries and suppliers affected, confidence level, potential significance and outstanding verification questions. The weekly brief is a change log and analytical triage, not a weekly reinvention of causal cost estimates.

\textit{Monthly European Defence Industrial Intelligence Report} (proposed 15 to 25 pages): consolidated monitoring indicators, month-on-month and year-on-year comparisons where definitions permit, procurement coordination trends, capacity and delivery signals, financing developments, documented case studies and an assessment of plausible fragmentation mechanisms. It will distinguish observed facts from derived arithmetic, scenarios, externally published estimates and Europa Structura's own tested findings. Country and equipment-family annexes may be produced for institutional subscribers under the same research-integrity rules.

\textit{Quarterly Strategic Assessment}: a deeper synthesis of changes in European industrial structure, investment capacity, joint procurement, competition, supply resilience and policy implementation. The assessment will reassess hypotheses, identify material data gaps and track whether previously identified policy measures show observable results. Exceptional alerts may be issued outside the cycle for major corroborated developments, subject to editorial review. Cadences and lengths remain proposed service specifications until collection and quality controls are piloted.

\subsection{Continuous Collection, Indicators and Analytical Continuity}
A monitored-event register will record source and publication dates, retrieval date, country, programme, equipment family, buyer, supplier, contract scope, announced and revised value, currency, quantities, delivery milestones, procurement method and relevant financing or capacity information where publicly disclosed. Unique identifiers will link successive updates and corrections to the same programme without treating each notice as a new contract. Versioned datasets, source snapshots and a reproducible codebook will preserve historical comparability.

A monitoring dashboard may track collaborative procurement shares using source-specific denominators; programme and contract volumes; documented unit-price and delivery changes; supplier participation and concentration; announced industrial investment and capacity expansions; supply-chain dependencies; and disclosed financing constraints. Indicators will be included only where definitions, coverage and data quality support them. Missing observations are not evidence of no activity, and changes in reporting coverage must not be represented as real economic change.

\subsection{Evidence Classification and Quality Controls}
Each finding will be labelled as (i) directly reported and source-verified, (ii) independently derived arithmetic, (iii) third-party model or projection, or (iv) hypothesis or scenario. 

Analytical confidence, source completeness and comparability must be recorded. High-impact claims require corroboration or an explicit single-source caveat. Editorial review will check factual accuracy, inference, commercial conflicts, double counting, and the difference between a changed headline and a changed underlying fact.

No recurring edition will convert an assumed percentage into an asserted European fragmentation-loss figure. Programme-level causal estimates may be introduced only after the matched comparison design in Sections 4 and 5 has been executed and reviewed. Open-source and legally obtained institutional data may be used subject to licensing, confidentiality and publication restrictions; classified material is outside the default research scope. Corrections, revised series, methods updates and funding or commissioned relationships will be disclosed in a public revision record as appropriate.

\subsection{Pilot Sequence and Sustainable Operation}
The initial implementation should be a bounded pilot rather than an immediate claim of comprehensive European coverage. During a proposed 90-day validation period, the research team would select two or three data-rich procurement classes, define inclusion rules, compile a historical baseline, test a source-monitoring workflow, publish internal prototype weekly briefs and a monthly report, and assess data gaps with an external methods reviewer. The pilot must test accuracy, repeatability, editorial effort and the usefulness of decisions supported, not merely report production speed.

After a satisfactory pilot, Europa Structura could offer a standardised recurring intelligence service and separately commissioned country or sector analyses. Subscription and commissioning arrangements must protect independent conclusions and disclose material conflicts. A staged expansion to additional defence categories and countries should follow demonstrated data quality and sustainable operating capacity, with no unsupported guarantee of comprehensive coverage.

\section{Implementation and Work Required Before Publication}
Before the first public intelligence edition, produce an annotated literature review; define comparable procurement classes and selection rules; establish a source-permission register, versioned data dictionary and repeatable collection process; validate a baseline dataset; pilot a weekly briefing and a monthly report; and establish editorial review, corrections, archival and conflict-of-interest procedures. Before publishing original causal cost estimates, independently validate sample cases, freeze the estimation plan, estimate error and sensitivity bands and obtain external methodological review. Do not introduce an invented euro-loss figure. Deliver the recurring service only at a cadence supported by reliable evidence collection and review capacity.

\section{Disclosure}
This paper is prepared as an independent institutional working draft for Europa Structura AISBL. Research funding, author roles, conflicts of interest and any commissioned relationships must be disclosed before release.

\newpage
\appendix
\section{Baseline Reproduction and Identification Protocol}
\label{app:replication}

\subsection{Baseline Definitions and Calculations}
The EDA's Defence Data 2025--2026 release of 16 July 2026 reports EU-27 2025 defence expenditure of €418 billion, approximately 20\% above 2024, and projects €454 billion for 2026. The 2025 value is a reported annual estimate based on Member State reporting; the 2026 value is a projection, not a final outturn. The release reports 2025 equipment procurement of €115 billion, a 24\% collaborative share and defence R\&D of €17 billion, and projects 2026 defence R\&D of €20 billion. These source-reported values are rounded; consult the full EDA tables and definitions before constructing precise time series \citep{noauthor_defence_nodate}.

For reproduction, apply the published 24\% collaboration share to the rounded €115 billion procurement total. This gives approximately €27.60 billion in collaborative procurement; the implied non-collaborative remainder is €87.40 billion. Both amounts are arithmetic derived from EDA inputs, not separate EDA figures; rounding and denominator conventions may change exact values.

For comparison only, applying the EDA's voluntary 35\% collaborative equipment-procurement benchmark to the unchanged €115 billion base gives €40.25 billion, €12.65 billion above the derived €27.60 billion baseline (an 11-percentage-point difference) \citep{noauthor_defence_2026}. Applying the Commission Roadmap's 40\% joint-procurement milestone to that same equipment denominator would give €46 billion, €18.40 billion above the derived baseline (16 percentage points) \citep{european_commission_readiness_roadmap_2025}. This second comparison is illustrative only: roadmap coverage and wording must be reconciled with the EDA equipment-procurement definition before assessing progress. Neither comparison represents savings, investment gains or a causal finding.

The change from the 2025 expenditure estimate to the 2026 projection is €36 billion, or approximately 8.61\% (the €36 billion difference divided by the €418 billion 2025 estimate). This compares an estimate with a projection and must not be described as a realised year-on-year increase.

\subsection{External Estimate and Coverage Limits}
The European Parliamentary Research Service study of 28 November 2024, “Improving the quality of European defence spending – Cost of non-Europe report,” estimates potential annual gains from deeper European cooperation in defence spending at €18 billion–€57 billion \citep{eprs_cost_non_europe_2024}. Its scope covers military forces and strategic assets, defence procurement and emerging technology research. It cannot be identified with procurement-specific savings or recalculated as a fixed percentage of 2025 total expenditure without reviewing its methodological bases, reference periods and overlap among components. Europa Structura must not rebrand this published range as its own original estimate.

The European Parliament's June 2026 briefing on joint capability development also cites the €18 billion–€57 billion range and discusses military platform diversity and the associated interoperability and logistics burdens \citep{eprs_joint_defence_capability_2026}. Those statements are supporting literature, not substitute observations for our matched-programme model. Earlier 2026 briefings citing €381 billion for 2025 predate the EDA's July 2026 revision to €418 billion. The latest EDA release governs this draft's headline baseline \citep{noauthor_defence_nodate}.

\subsection{Proposed Identification Tests}
The proposed estimand is the difference in discounted life-cycle resource costs between an observed programme and a credible coordinated-procurement counterfactual delivering comparable outputs and service levels. Comparisons should specify quantities, sustainment, R\&D, coordination overhead, delivery timing, inflation adjustment and currency basis. The estimate should net resilience, transition and coordination costs where they can be measured. No Europe-wide total is justified unless programme coverage and identification support aggregation.

The empirical tests are: (1) select two or three equipment or support-service classes with sufficiently disclosed contracts, enumerate awards and modifications, and match joint and national programmes on requirements, quantity, delivery cohort, complexity and sustainment terms; (2) test whether documented coordination changes precede changes in order scale, unit price, delivery or supplier investment, accounting for geopolitical and inflation shocks; (3) assess financing effects only where cash-flow and investment evidence can be corroborated, treating undisclosed capital expenditure as missing data; and (4) measure potential offsets from supplier concentration, reduced redundancy, lost sovereign capacity and transition costs.

Before estimation, register source permissions and coverage, define inclusion and exclusion rules, freeze the analysis plan, preserve programme-level calculations and run sensitivity checks. Seek independent review of identification assumptions. If causal identification is not credible, report descriptive results and limitations instead.

\subsection{Sensitivity Illustration (Not Evidence of Savings)}
For arithmetic sensitivity only, hypothetical net cost differentials of 2\%, 5\% and 10\% applied to a defined €10 billion eligible sample produce €0.2 billion, €0.5 billion and €1.0 billion, respectively. Neither the rates nor sample eligibility are empirically established. These scenarios must not be described as EU savings or estimates of actual waste.

\subsection{Publication Claims Register}
Verified: EDA expenditure and procurement totals, reported collaboration share, reported R\&D, EDA benchmark and Commission roadmap milestone, with their respective sources and dates.
Derived arithmetic: €27.6 billion collaborative, €87.4 billion other procurement, €12.65 billion benchmark gap and €18.4 billion illustrative roadmap gap.
Third-party model: EPRS €18 billion–€57 billion annual cost-of-non-Europe range.
Not established: Europa Structura's own causal fragmentation premium, employment consequences, GDP multiplier, realised cost savings or programme-level productivity gains.

\newpage
\bibliographystyle{elsarticle-harv}
\bibliography{dsr}

\end{document}